\documentclass[twocolumn]{aastex701}

\usepackage{amsmath}

\begin{document}

\title{A Stability-Filter Hypothesis for Circumbinary Planets}

\author[orcid=0009-0008-0600-3743]{Qunfeng Jiang}
\affiliation{Department of Earth and Planetary Sciences, The University of Hong Kong, Pokfulam Road, Hong Kong}
\email{qfjiang@connect.hku.hk}  

\author[orcid=0000-0003-1930-5683]{Man Hoi Lee}
\affiliation{Department of Earth and Planetary Sciences, The University of Hong Kong, Pokfulam Road, Hong Kong}
\affiliation{Department of Physics, The University of Hong Kong, Pokfulam Road, Hong Kong}
\affiliation{Hong Kong Institute for Astronomy and Astrophysics, Hong Kong}
\email{mhlee@hku.hk}

\begin{abstract}
Circumbinary planets orbit in non-axisymmetric and time-dependent gravitational potentials, making their formation, migration, and long-term survival fundamentally different from those of planets around single stars.
We present a uniform, population-level analysis
of the dynamical state of all confirmed circumbinary planets in terms of their free eccentricities and their distances from the dynamical stability boundary.
The free eccentricity, which quantifies the free epicyclic motion disentangled from binary-driven forced oscillations, is extracted using $N$-body integration combined with frequency-domain analysis.
We find that the circumbinary planet population is dynamically cold, with most planets exhibiting $e_{\rm free} \lesssim 0.1$ and the median value of $e_{\rm free} = 0.042$.
A two-sample Kolmogorov–Smirnov test shows that the circumbinary free-eccentricity distribution is statistically distinct from the eccentricity distribution of planets orbiting single stars.
We also find that most of the innermost circumbinary planets reside near the outer dynamical stability boundary that accounts for the dependence on the eccentricity of the planet.
A Monte Carlo experiment shows that the circumbinary eccentricity distribution can be reproduced by applying an eccentricity-dependent stability filter to a single-star–like eccentricity distribution.
These results support an interpretation in which long-term dynamical stability sculpts the orbital architecture of circumbinary planets, implying dynamical removal of circumbinary planets by ejection, collision, and rare circumstellar capture.
\end{abstract}

\section{Introduction} 

Planets orbiting binary stars experience gravitational environments that differ
fundamentally from those around single stars.  The non-axisymmetric and
time-dependent gravitational potential generated by a stellar binary introduces perturbations that can significantly alter planetary formation,
migration, and long-term orbital stability
\citep[e.g.,][]{HolmanWiegert1999, Moriwaki2004, Paardekooper2012, Rafikov2013}.
Despite these challenges, a growing population of circumbinary planets
has been discovered, primarily by the \textit{Kepler}
mission \citep[e.g.,][]{Doyle2011, Welsh2012, Orosz2012a, Orosz2012b}, demonstrating that
planet formation and survival in binary systems are not only possible but can
give rise to dynamically rich architectures.

One of the most striking observational features of circumbinary planets is their preferential location near the dynamical stability boundary beyond which long-term stable orbits are permitted \citep{HolmanWiegert1999, Quarles2018, Georgakarakos2024}.
Studies have shown that this concentration cannot be explained by detection biases alone \citep{Martin2014, Li2016}. Current theoretical studies of circumbinary planet formation generally adopt a scenario in which planets form at larger distances in circumbinary disks and subsequently migrate inward through disk–planet interactions, eventually halting near the inner cavity carved by the central binary \citep[e.g.,][]{PierensNelson2008, PierensNelson2013, KleyHaghighipour2014, Thun2018, Kley2019}. These models explore how disk structure, binary-driven disk eccentricity, and migration physics influence the final orbital locations of planets, but rely on uncertain assumptions regarding initial conditions, disk properties, and planet growth histories. Dynamical studies have also examined the outcomes of planets that cross into unstable regions \citep[e.g.,][]{Sutherland2016}. However, a systematic understanding of why circumbinary planets both accumulate near the stability boundary and survive there over long timescales --- across systems with diverse binary properties --- has yet to be established.

Previous studies of circumbinary orbital stability have demonstrated that planetary eccentricity plays a central role in determining long-term survival, with higher eccentricities generally associated with a reduced stable region and an increased likelihood of instability \citep[e.g.,][]{HolmanWiegert1999,Quarles2018,Georgakarakos2024}. However, in circumbinary systems, the interpretation of eccentricity is complicated by the presence of binary-driven forced oscillations, making it difficult to assess the intrinsic dynamical excitation of planets using the osculating Keplerian eccentricity alone. This ambiguity complicates population-level analysis of eccentricities in circumbinary systems and hinders direct comparison with the eccentricity distribution of planets orbiting single stars.
A natural way to revisit this problem is to consider the free eccentricity, which isolates the intrinsic epicyclic motion of a circumbinary planet from forced oscillations imposed by the binary potential \citep{LeePeale2006, LeungLee2013, WooLee2020}. By characterizing circumbinary planets in terms of their free eccentricities, it becomes possible to re-examine their eccentricity distribution at the population level and to assess how intrinsic orbital excitation may relate to dynamical stability.
In this context, a population-level analysis of free eccentricity --- together with orbital location relative to the stability boundary --- provides a new avenue for exploring the physical origin of the observed pile-up of circumbinary planets near the stability limit, without presupposing specific formation pathways or removal mechanisms.

In this work, we present the first uniform, population-level extraction of free
eccentricities for all confirmed circumbinary planets, providing a new basis for
assessing their intrinsic orbital excitation.
In Section~\ref{sec:methods}, we describe our methodology in detail, beginning
with the theoretical framework for circumbinary orbital motion and the definition
of free eccentricity (as well as forced eccentricity and free inclination).
We then outline the sample selection and initial condition setup, the $N$-body
integrations, the frequency-domain analysis used to extract the circumbinary orbital parameters,
and the definition of the dynamical stability boundary.
In Section~\ref{sec:results}, we present the extracted free eccentricities (and other parameters) of all
known circumbinary planets and compare their distribution with
that of planets orbiting single stars.
In Section~\ref{sec:hypothesis}, we formulate an eccentricity-dependent
stability-filter hypothesis and implement a forward-modeling experiment in which
a single-star-like eccentricity distribution is subjected to a stability-based
selection.
In Section~\ref{sec:discussion}, we discuss the implications of our results on the mainstream circumbinary planet formation and migration scenario.
We further discuss the dynamical fates of planets removed by instability,
including ejection, collision, and capture into circumstellar orbits.
We summarize our main conclusions in Section~\ref{sec:conclusions}.

\section{Methods} \label{sec:methods}

\subsection{Theoretical Framework for Circumbinary Orbital Motion}

In the epicyclic framework of \citet{LeePeale2006} and \citet{LeungLee2013}, the circumbinary motion of an object of negligible mass (i.e., a test particle) on a nearly circular and nearly coplanar orbit about the center of mass of the binary is described as small
deviations about a guiding center of radius $R_0$, which is in uniform circular motion in the binary plane.
Specifically, the cylindrical coordinates of the orbit are written as
\begin{equation}
R = R_0 + R_1(t), \quad
\phi = \phi_0(t) + \phi_1(t), \quad
z = z_1(t),
\label{eq:gc_expansion}
\end{equation}%
where $|R_1| \ll R_0$, $|\phi_1| \ll 1$, $|z_1| \ll R_0$, $\phi_0(t) = n_0 t + \varphi_0$, and $n_0$ is the mean motion.

Within this epicyclic framework, the $R$-$\phi$ motion of a circumbinary object may
be interpreted as the superposition of three distinct components:
(i) circular motion of the guiding center at radius $R_0$ and frequency $n_0$,
(ii) free epicyclic oscillations about this guiding center at frequency
$\kappa_0$, and
(iii) forced oscillations driven by the non-axisymmetric and time-dependent
binary potential.
To first order in the binary eccentricity $e_{AB}$, the radial motion can be
written as
\begin{equation}
\begin{aligned}
R = R_0 \Big\{ 1
&- e_{\mathrm{free}} \cos(\kappa_0 t + \psi)
- C_0 \cos M_B \\
&- \sum_{k=1}^{\infty} \Big[
  C_k^0 \cos\!\bigl(k(\phi_0 - M_B - \varpi_B)\bigr) \\
&
+ C_k^+ \cos\!\bigl(k(\phi_0 - \varpi_B) - (k+1) M_B\bigr) \\
&
+ C_k^- \cos\!\bigl(k(\phi_0 - \varpi_B) - (k-1) M_B\bigr)
\Big]
\Big\} ,
\end{aligned}
\label{eq:R_solution}
\end{equation}%
where the free eccentricity $e_{\rm free}$ and $\psi$ are constants set by the initial conditions and
characterize the free epicyclic motion.
The angles $M_B = n_{AB} t + \varphi_{AB}$ and $\varpi_{AB}$ are the mean anomaly and longitude of periapse of the secondary of the binary, and
the coefficients $C_0$, $C_k^0$ and $C_k^{\pm}$ describe forced oscillations at characteristic
frequencies associated with the binary potential.
The vertical motion can be described as a harmonic oscillator $\ddot{z}_1+\nu_0^2 z_1=0$ with the solution
\begin{equation}
z=z_1=R_0\,i_{\mathrm{free}}\cos(\nu_0 t+\zeta),
\label{eq:z_solution}
\end{equation}%
where the free inclination $i_{\mathrm{free}}$ and $\zeta$ are constants.
Explicit expressions for the frequencies $n_0$, $\kappa_0$, and $\nu_0$ and the coefficients of the forced oscillation terms to first order in $e_{AB}$ and in the deivation from circular motion are given by \citet{LeungLee2013}, with the modification of the epicyclic frequency $\kappa_0$ by the 3:1 mean-motion resonance discussed by \cite{WooLee2020}. The frequencies $\kappa_0 < n_K < n_0 < \nu_0$, where the Keplerian mean motion at $R_0$, $n_K = \left[G\left(m_A + m_B\right)/R_0^3\right]^{1/2}$, is introduced as a convenient reference frequency, and $m_A$ and $m_B$ are the masses of the primary and secondary of the binary, respectively.

A key feature of this decomposition is the clear separation between the free and
forced components of the orbital motion.
The free eccentricity $e_{\rm free}$ is an intrinsic dynamical quantity that
measures the amplitude of the planet's epicyclic motion about its guiding
center, whereas the forced components are phase-locked to the binary orbit and
persist even in the absence of intrinsic excitation.
In particular, a non-zero binary eccentricity introduces a forced term at the frequency $n_0$, commonly referred to as the forced eccentricity $e_{\rm forced} = C_1^{-}$.
In the limit $a_{AB}/R_0 \ll 1$, where $a_{AB}$ is the orbital semimajor axis of the binary, its leading-order scaling is given by
\begin{equation}
e_{\rm forced}
\approx
\frac{5}{4}\,e_{AB}\,
\frac{m_A - m_B}{m_A + m_B}\,
\frac{a_{AB}}{R_0},
\label{eq:eforced}
\end{equation}%
which vanishes for an equal-mass binary.
The epicyclic framework therefore provides a physically transparent description
of non-Keplerian circumbinary motion and motivates the use of free eccentricity
as a fundamental diagnostic of the intrinsic dynamical state of circumbinary planets.

\subsection{Sample and Initial Conditions}

Our sample consists of all confirmed circumbinary exoplanets as of mid--2026 that have sufficiently constrained orbital solutions for dynamical integration.
It comprises all well-characterized circumbinary planets
discovered by the \textit{Kepler} mission, supplemented by systems identified by
\textit{TESS} and the BEBOP radial-velocity (RV) survey.
A summary of the circumbinary planets included in our analysis, together with their planet-to-binary mass ratios $m_p/(m_A+m_B)$, binary mass ratios $m_A/m_B$, orbital semimajor axes $a_{AB}$, and eccentricities $e_{AB}$, and discovery methods, facilities, and original discovery references,
is provided in Table~\ref{tab:circumbinary_planets}.

\begin{deluxetable}{l c c c c l l l}
\tablecaption{
Confirmed Circumbinary Planets with Well-defined Orbital Solutions\label{tab:circumbinary_planets}
}
\tablehead{
\colhead{Planet Name} & \colhead{$m_p/(m_A+m_B)$} & \colhead{$m_A/m_B$} & \colhead{$a_{AB}$ (au)} & \colhead{$e_{AB}$} & \colhead{Method} & 
\colhead{Facility} & \colhead{Discovery Reference}
}
\startdata
Kepler-16 b      & $3.54\times10^{-4}$ & 3.405 & 0.2241 & 0.15944 & Transit &  \textit{Kepler} & \citet{Doyle2011} \\
Kepler-34 b      & $1.07\times10^{-4}$ & 1.027 & 0.2285 & 0.52087 & Transit &  \textit{Kepler} & \citet{Welsh2012} \\
Kepler-35 b      & $7.36\times10^{-5}$ & 1.097 & 0.1760 & 0.14210 & Transit &  \textit{Kepler} & \citet{Welsh2012} \\
Kepler-38 b      & $1.74\times10^{-4}$ & 3.808 & 0.1469 & 0.10320 & Transit &  \textit{Kepler} & \citet{Orosz2012b} \\
Kepler-47 b      & $4.78\times10^{-6}$ & 2.798 & 0.0814 & 0.02880 & Transit &  \textit{Kepler} & \citet{Orosz2012a} \\
Kepler-47 c      & $7.34\times10^{-6}$ & 2.798 & 0.0814 & 0.02880 & Transit &  \textit{Kepler} & \citet{Orosz2012a} \\
Kepler-47 d      & $4.40\times10^{-5}$ & 2.798 & 0.0814 & 0.02880 & Transit &  \textit{Kepler} & \citet{Orosz2019} \\
PH1 b            & $2.79\times10^{-5}$ & 3.579 & 0.1744 & 0.21170 & Transit &  \textit{Kepler} & \citet{Schwamb2013} \\
Kepler-413 b     & $1.48\times10^{-4}$ & 1.513 & 0.1015 & 0.03650 & Transit &  \textit{Kepler} & \citet{Kostov2014} \\
Kepler-453 b     & $3.83\times10^{-7}$ & 4.839 & 0.1854 & 0.05240 & Transit &  \textit{Kepler} & \citet{Welsh2015} \\
Kepler-1647 b    & $6.63\times10^{-4}$ & 1.261 & 0.1276 & 0.16020 & Transit &  \textit{Kepler} & \citet{Kostov2016} \\
Kepler-1661 b    & $4.63\times10^{-5}$ & 3.210 & 0.1870 & 0.11200 & Transit &  \textit{Kepler} & \citet{Socia2020} \\
TOI-1338 b       & $6.79\times10^{-5}$ & 3.490 & 0.1288 & 0.15601 & Transit &  \textit{TESS}   & \citet{Kostov2020} \\
TOI-1338 c       & $1.45\times10^{-4}$ & 3.601 & 0.1321 & 0.15552 & RV      &  Multiple        & \citet{Standing2023} \\
TIC~172900988~b  & $1.01\times10^{-3}$ & 1.030 & 0.1920 & 0.44779 & Transit &  \textit{TESS}   & \citet{Kostov2021} \\
BEBOP-3 b        & $3.96\times10^{-4}$ & 4.141 & 0.1208 & 0.06326 & RV      &  \textit{SOPHIE} & \citet{Baycroft2025} \\
\enddata
\end{deluxetable}

For each system, we construct a consistent set of initial conditions in the form
of a Cartesian state vector.
Whenever available, we adopt best-fitting state vectors reported in the
literature from self-consistent $N$-body modeling.
For circumbinary systems where only osculating Keplerian orbital elements are reported, we construct
the corresponding Cartesian state vectors by converting the published orbital
elements at the specified epoch.
In particular, for several early \textit{Kepler} systems, including
Kepler--16, Kepler--34, and Kepler--35, we adopt the best-fitting state
vectors reported by \citet{LeungLee2013}.

For systems with updated or multiple orbital solutions, additional care is required.
The Kepler--47 system hosts three planetary companions, and revised orbital
solutions have been published following the discovery of planet d
\citep{Orosz2019}.
In this work, we adopt this most recent set of best-fitting state vectors.
For TIC~172900988\,b, the discovery study by \citet{Kostov2021} reports multiple families of
best-fitting orbital solutions, and we adopt Solution~1
as the fiducial initial conditions for our numerical integration.

For a small number of systems, the published orbital information does not
correspond to a unique best-fitting solution.
In particular, for PH1\,b, TOI--1338\,c, and BEBOP--3\,b, only median values
or summary statistics of the fitted orbital elements are reported, and the
combination of these parameters does not necessarily correspond to a single
best-fit orbital solution.

For BEBOP--3\,b discovered by RV, the orbital solutions reported by
\citet{Baycroft2025} are given as posterior median values of mean orbital
elements rather than as an osculating Cartesian state vector.
Moreover, the planet mass is reported under the assumption that the planetary
orbit is coplanar with the binary.
We therefore construct approximate initial conditions by treating the reported
mean elements as osculating elements at the reference epoch, assuming coplanarity
with the binary, and setting the longitude of the ascending node to zero.
This approximation is sufficient for including BEBOP--3\,b in our analysis as its $e_{\rm free} \gg e_{\rm forced}$ (and other forced oscillation terms) (see below).

Special care is taken in the treatment of the TOI--1338 system, for which we perform a separate analysis of planets b and c.
For the inner planet TOI--1338\,b, we adopt the binary and planet~b parameters from the
transit-based analysis presented in \citet{Kostov2020}.
For the outer planet TOI--1338\,c, detected via RV observations, we adopt the binary and planet~c parameters reported by
\citet{Standing2023}, with the following assumptions.
The orbital solution of TOI--1338\,c lacks a fully specified
orbital inclination and longitude of the ascending node.
In addition, only an upper limit on the Keplerian eccentricity
($e_p \lesssim 0.16$) is reported, and dynamical stability analysis indicates
that the mutual inclination of the system must be $\la 40^\circ$.
Given these limitations, we assume that the orbit of TOI--1338\,c is circular
and coplanar with that of the inner planet, and we set the longitude of the
ascending node to zero when constructing the initial conditions.
For self-consistency, we additionally include
planet~b using orbital elements from \citet{Kostov2020}, converted into
Cartesian state vectors at the same reference epoch.

For each system, the initial conditions are transformed into a coordinate system where the reference plane is the invariable plane and the $z$-axis is aligned with the conserved
total angular momentum of the system.
Following this rotation, the system is expressed in Jacobi coordinates, which
provide a natural hierarchical description of circumbinary configurations and
are well-suited for symplectic integration schemes.
The complete set of initial conditions adopted in this work is listed in Table \ref{tab:initial_conditions} in the Appendix, with the masses, positions, and velocities in units of $M_\odot$, au, and au\,yr$^{-1}$, respectively.

\subsection{Numerical Integrations and Frequency-Domain Analysis}
\label{sec:frequency_analysis}

To determine the free eccentricity without relying on analytic approximations,
we perform direct $N$-body integrations of the circumbinary systems in our
sample and extract the intrinsic epicyclic motion from the radial coordinate using frequency-domain techniques \citep{WooLee2020}.
The integrations are carried out using the symplectic Wisdom--Holman method
\citep{WisdomHolman1991}, implemented in the \texttt{SWIFT} integration package
\citep{LevisonDuncan1994}, with the modification for comparable-mass
bodies described by \citet{LeePeale2003}.
The central binary and all confirmed circumbinary planets are treated as massive
bodies, and no test-particle approximation is imposed.
For each system, a constant timestep $\Delta t$ is adopted to adequately resolve the binary
orbital motion with sufficient accuracy.
The total integration time $T_\text{int}$ spans many planetary orbital periods and the state of the system is recorded at uniform output interval $\zeta$, producing evenly sampled
time series with sufficient frequency resolution for subsequent frequency-domain analysis.
The numerical integration setup of each system is
summarized in Table~\ref{tab:cbp_combined}.

\begin{deluxetable*}{l c c c}
\tablecaption{
Numerical Integration Parameters
}
\label{tab:cbp_combined}

\tabletypesize{\scriptsize}
\tablewidth{0pt}

\tablehead{
\colhead{System} &
\colhead{$T_{\rm int}$ (yr)} &
\colhead{$\Delta t$ (yr)} &
\colhead{$\zeta$ (yr)}
}
\startdata
Kepler--16
& $5\times10^{3}$ & $1\times10^{-3}$ & $5\times10^{-3}$ \\
Kepler--34
& $3\times10^{3}$ & $5\times10^{-4}$ & $3\times10^{-3}$ \\
Kepler--35
& $2\times10^{3}$ & $3\times10^{-4}$ & $2\times10^{-3}$ \\
Kepler--38
& $2\times10^{3}$ & $3\times10^{-4}$ & $2\times10^{-3}$ \\
Kepler--47
& $2\times10^{4}$ & $2\times10^{-4}$ & $2\times10^{-3}$ \\
PH1
& $2\times10^{3}$ & $5\times10^{-4}$ & $2\times10^{-3}$ \\
Kepler--413
& $2\times10^{3}$ & $2\times10^{-4}$ & $2\times10^{-3}$ \\
Kepler--453
& $2\times10^{3}$ & $5\times10^{-4}$ & $2\times10^{-3}$ \\
Kepler--1647
& $2\times10^{5}$ & $2\times10^{-4}$ & $2\times10^{-3}$ \\
Kepler--1661
& $2\times10^{3}$ & $5\times10^{-4}$ & $2\times10^{-3}$ \\
TOI--1338 b
& $1.5\times10^{3}$ & $3\times10^{-4}$ & $1.5\times10^{-3}$ \\
TOI--1338 c
& $1.5\times10^{3}$ & $3\times10^{-4}$ & $1.5\times10^{-3}$ \\
TIC~172900988
& $3\times10^{3}$ & $5\times10^{-4}$ & $3\times10^{-3}$ \\
BEBOP--3
& $1\times10^{5}$ & $3\times10^{-4}$ & $1.5\times10^{-3}$ \\
\enddata

\end{deluxetable*}

For each system, we construct the normalized radial displacement time series
$R(t)/R_0$, where the guiding-center radius $R_0$ is defined as the midpoint
between the maximum and minimum orbital radii attained over the integration
interval, $R_0=(R_{\max}+R_{\min})/2.$
This definition provides a robust estimate of $R_0$ that is
insensitive to short-period oscillations \citep{LeungLee2013}.
The uniformly sampled time series is analyzed using a fast Fourier transform
(FFT), yielding a power spectrum with well-defined peaks corresponding to the
characteristic frequencies predicted by the epicyclic theory.
Spectral leakage arising from the finite integration duration is mitigated by
applying a Bartlett window, with the corresponding amplitude correction applied
consistently.
The frequency resolution of the power spectrum is given by
$
\Delta\omega=\pi/(M\zeta),
$
where $M$ is the number of sampled data points and $\zeta$ is the output
interval.
All integrations are designed to satisfy $\Delta\omega \ll |n_0-\kappa_0|$,
ensuring reliable separation of free and forced components.
Rather than relying on a single Fourier bin, we calculate the amplitude $A$ of a peak by summing the power contained in the frequency bins spanning the peak, i.e.,
$
A=[2\sum_{k=1}^{N_{\rm peak}} P_k]^{1/2},
$
if the peak comprises $N_{\rm peak}$ adjacent bins with powers $P_k$.
This procedure reduces sensitivity to numerical noise and finite sampling effects.

The free eccentricity $e_{\rm free}$ is determined from the amplitude of the peak at the epicyclic frequency $\kappa_0$.
Forced oscillation components are identified near the analytic frequencies predicted by the theoretical framework, including the forced eccentricity term at the mean motion $n_0$ and additional terms at binary-driven frequencies.
For all systems considered, the extracted $e_\text{forced}$  is found to be
consistent with analytic expectation (Equation (\ref{eq:eforced})), providing an internal validation of the
frequency-domain methodology.
Finally, we also apply the frequency-domain analysis to the time series $z(t)/R_0$ to determine the free inclination $i_\text{free}$.

\subsection{Stability Boundary}
\label{sec:stability_boundary}

To place the measured free eccentricities of circumbinary planets in a broader
dynamical context, we evaluate their orbital locations relative to the
stability boundaries imposed by the central binaries.
Rather than adopting earlier coplanar and circular-orbit criteria
(e.g., \citealt{HolmanWiegert1999}), we employ the recent empirical stability
boundaries derived by \citet{Georgakarakos2024}, which were calibrated using
extensive numerical integrations and, for the first time, systematically
incorporate eccentric and inclined planetary orbits.

\citet{Georgakarakos2024} provide
empirical expressions for both the inner and outer critical semimajor axes,
$a_i^{\rm cr}$ and $a_o^{\rm cr}$,
which delimit the fully unstable region ($a < a_i^{\rm cr}$), the fully stable
region ($a > a_o^{\rm cr}$), and an intermediate mixed zone.
The critical boundaries are given by
\begin{equation}
\begin{aligned}
a_i^{\rm cr} &= a_{AB} \times 10^{(\mathbf{B}_i \pm \mathbf{C}_i)\cdot\mathbf{X}_i}, \\
a_o^{\rm cr} &= a_{AB} \times 10^{(\mathbf{B}_o \pm \mathbf{C}_o)\cdot\mathbf{X}_o},
\end{aligned}
\label{eq:geo2024_crit}
\end{equation}%
where $a_{AB}$ is the binary semimajor axis
and $(\mathbf{B}_{i,o} \pm \mathbf{C}_{i,o})\cdot\mathbf{X}_{i,o}$ denotes the dot
product between the vectors of fitted coefficients $\mathbf{B}_{i,o}$ (with
associated uncertainty vectors $\mathbf{C}_{i,o}$) and the corresponding
parameter vectors
\begin{equation}
\begin{aligned}
    \mathbf{X}_i &= (
1        , M_{lb}    , I_m      , e_{AB} ,
e_p      , M_{lb}^2  , I_m^2    , e_{AB}^2 , 
e_p^2    , M_{lb}e_{AB} , \\ & \qquad M_{lb}e_p , I_m e_{AB} ,
M_{lb}e_{AB}^2 , M_{lb}e_p^2 , I_m^2 e_{AB} , M_{lb}^3
)    ,
\end{aligned}
\end{equation}%
and
\begin{equation}
\begin{aligned}
\mathbf{X}_o &= (
1        , M_{lb}    , I_m      , e_{AB} ,
e_p      , M_{lb}^2  , I_m^2    , e_{AB}^2 ,
e_p^2    , I_m e_{AB} , \\ & \qquad I_m e_p , I_m^2 e_{AB} ,
M_{lb}^3 , I_m^3     , e_{AB}^3 , e_p^3
) ,
\end{aligned}
\end{equation}%
where $M_{lb} \equiv \log_{10}[m_B/(m_A+m_B)]$, $I_m$ is the mutual inclination between the orbits of the binary and the planet, and $e_p$ is the planetary eccentricity.
We adopt the coefficient vectors $\mathbf{B}_{i,o}$ and the uncertainty vectors $\mathbf{C}_{i,o}$ in Equations (11) and (12) of \citet{Georgakarakos2024} that come from fitting simulations with $e_p \le 0.8$.
As noted by \citet{Georgakarakos2024}, the planetary mass plays a
negligible role and is therefore omitted from the fitting formulae.
It is also important to note that, in these empirical stability criteria, the planetary eccentricity $e_p$ corresponds to the initial osculating Keplerian eccentricity.

\section{Results} \label{sec:results}

\subsection{Free Eccentricities of Circumbinary Planets}

\begin{figure*}[t]
\centering

    \gridline{\fig{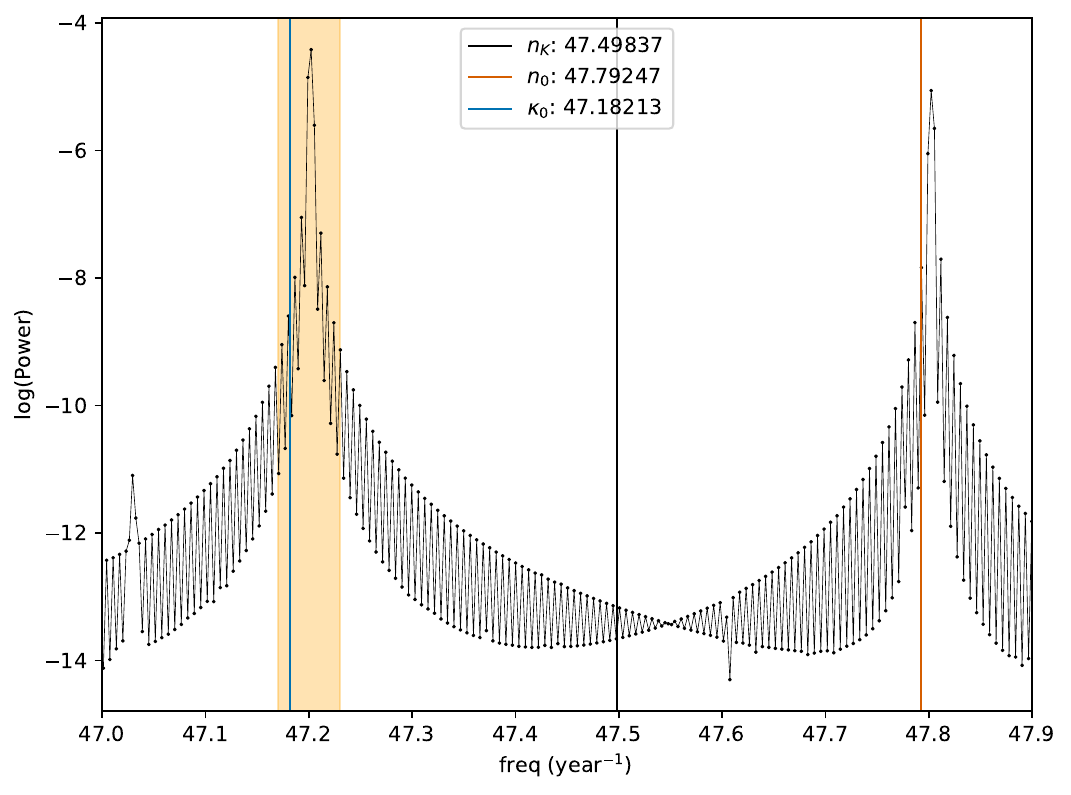}{0.48\textwidth}{}
            \fig{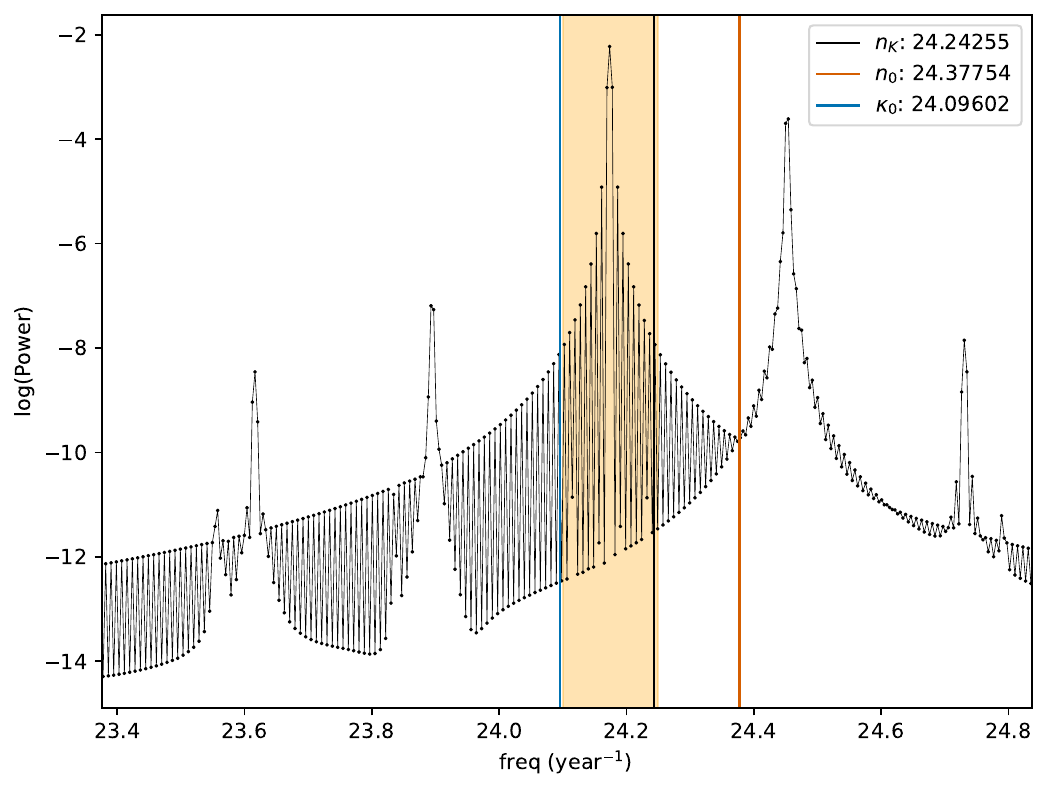}{0.47\textwidth}{}
    }
\caption{
Representative power spectra from FFT of $R(t)/R_0$ for Kepler-47~b (left panel) and TOI-1338~b (right panel).
The red, black, and blue solid lines indicate the analytically predicted
frequencies $n_0$, $n_{\mathrm{K}}$, and $\kappa_{0}$,
respectively.
The shaded yellow region highlights the frequency interval
over which the power is summed to compute $e_{\rm free}$.
}
\label{fig:ps_examples}
\end{figure*}

For each circumbinary exoplanet system listed in
Table~\ref{tab:circumbinary_planets}, we compute the Fourier power spectrum of $R(t)/R_0$ as described in
Section~\ref{sec:frequency_analysis}.
Representative examples of the resulting power spectra are shown in
Figure~\ref{fig:ps_examples}.
Across all the power spectra, two dominant peaks are clearly visible.
The lower-frequency peak corresponds to the free eccentricity 
$e_{\rm free}$ at the epicyclic frequency
$\kappa_0$, while the higher-frequency peak corresponds to the forced eccentricity 
$e_{\rm forced}$ at the mean motion
$n_0$.
The shaded yellow region in Figure \ref{fig:ps_examples} highlights the frequency interval over which the power
is summed to compute $e_{\rm free}$.
The dynamical quantities derived from our analysis --— $R_0$, $e_{\rm free}$, $e_{\rm forced}$, and the free inclination $i_{\rm free}$ measured from the vertical motion —-- are presented in
Table~\ref{tab:cbp_dynamics}.
The values of $e_{\rm free}$ and $e_{\rm forced}$ for Kepler-16~b, Kepler-34~b, and Kepler-35~b agree with those found by \citet{WooLee2020}.

\begin{deluxetable*}{lcccc}
\tablecaption{
Free and Forced Eccentricities and Free Inclinations from FFT Analysis
\label{tab:cbp_dynamics}
}
\tablehead{
\colhead{Planet} &
\colhead{$R_0$ (au)} &
\colhead{$e_{\rm free}$} &
\colhead{$e_{\rm forced}$} &
\colhead{$i_{\rm free}$ (deg)}
}
\startdata
Kepler--16 b        & 0.70148 & 0.02825 & 0.03569 & 0.31791 \\
Kepler--34 b        & 1.08014 & 0.19684 & 0.00153 & 1.85188 \\
Kepler--35 b        & 0.59332 & 0.03653 & 0.00245 & 1.03749 \\
Kepler--38 b        & 0.46136 & 0.03352 & 0.02369 & 0.18306 \\
Kepler--47 b        & 0.28328 & 0.01046 & 0.00487 & 0.16365 \\
Kepler--47 c        & 0.96272 & 0.04581 & 0.00147 & 1.54232 \\
Kepler--47 d        & 0.69767 & 0.02391 & 0.00199 & 1.12854 \\
PH1 b               & 0.62899 & 0.09584 & 0.03982 & 2.64931 \\
Kepler--413 b       & 0.35050 & 0.12810 & 0.00254 & 4.01710 \\
Kepler--453 b       & 0.78509 & 0.03862 & 0.01013 & 2.23902 \\
Kepler--1647 b      & 2.71769 & 0.05869 & 0.00105 & 2.86810 \\
Kepler--1661 b      & 0.62270 & 0.02233 & 0.02204 & 0.90969 \\
TOI--1338 b         & 0.44763 & 0.12581 & 0.03005 & 0.93635 \\
TOI--1338 c         & 0.78981 & 0.01239 & 0.01734 & 0.00162 \\
TIC~172900988 b     & 0.86308 & 0.08619 & 0.00168 & 1.34324 \\
BEBOP--3 b          & 1.44291 & 0.24407 & 0.00383 & 0.00000 \\
\enddata
\end{deluxetable*}

The measured $e_{\rm free}$ spans more than an order of magnitude across the
sample, ranging from $e_{\rm free} \sim 0.01$ for Kepler-47~b to
$e_{\rm free}\simeq0.24$ for BEBOP--3~b.
Nevertheless, the majority of systems exhibit intrinsically low
$e_{\rm free}$, with a median value of $e_{\rm free}\simeq0.04$.
No strong correlation is apparent between $e_{\rm free}$ and the binary mass
ratio, binary eccentricity, or planet--binary mass ratio at this stage.
The forced eccentricity $e_{\rm forced}$ is generally small
($e_{\rm forced} \la 0.04$) but can be comparable to or even exceed
$e_{\rm free}$ in some systems (e.g., Kepler-16~b and Kepler-1661~b).
The free inclination $i_{\rm free}$ does not exceed a few degrees
(median $i_{\rm free} = 1{\fdg}1$ and $i_{\rm free} \lesssim 4^\circ$),
consistent with the observed near-coplanarity of circumbinary planets with
their host binaries.
As noted in previous studies, moderate vertical excitation has only a secondary
effect on the location of the stability boundaries compared to eccentricity
\citep[][]{Georgakarakos2024}.

\begin{figure*}[t]
\centering
\includegraphics[width=0.7\textwidth]{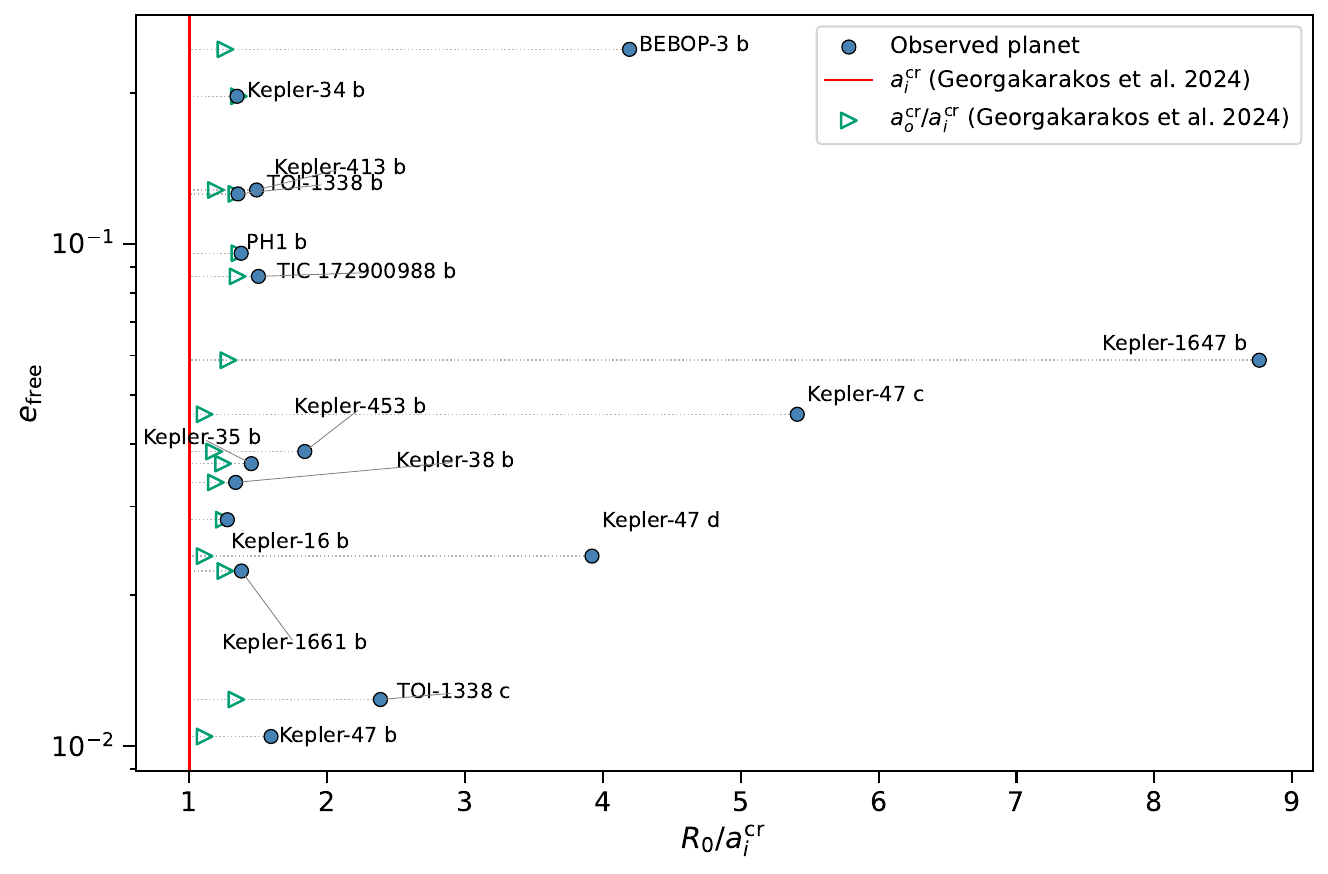}
\caption{
Free eccentricity $e_{\mathrm{free}}$ of circumbinary planets as a function of the
guiding-center radius normalized by the inner critical semimajor axis,
$R_{0}/a_{i}^{\mathrm{cr}}$.
Blue circles denote the measured $e_{\rm free}$.
Open triangles indicate the outer critical stability boundaries
$a_{o}^{\mathrm{cr}}/a_{i}^{\mathrm{cr}}$. Both $a_i^{\rm cr}$ and $a_o^{\rm cr}$ are from the empirical
expressions of \citet{Georgakarakos2024}.
In this normalization, the inner stability boundary is located at unity.
For systems hosting multiple planets, the stability boundaries are evaluated
using the innermost planet.
}
\label{fig:efree_vs_R0}
\end{figure*}

Figure~\ref{fig:efree_vs_R0} shows the extracted $e_{\rm free}$
(blue circles) as a function of the guiding-center radius $R_0$ normalized by the inner critical semimajor axis $a_i^{\rm cr}$.
The outer critical semimajor axes $a_o^{\rm cr}$ normalized by $a_i^{\rm cr}$ are also plotted as open triangles for comparison.
Both $a_i^{\rm cr}$ and $a_o^{\rm cr}$ are computed from the empirical expressions of \citet{Georgakarakos2024} (see Section \ref{sec:stability_boundary}).
For systems hosting multiple planets, the stability boundaries are evaluated
using the innermost planet and applied as system-level reference limits.
The empirical fits provide not only the central values of the stability
boundaries but also formal uncertainties $\mathbf{C}_{i,o}$ associated with the fitted
coefficients $\mathbf{B}_{i,o}$.
We find that these uncertainties are typically at the level of $\sim 1$--3\% for
the inner boundary and only slightly larger for the outer boundary and that their omission does not affect any of the qualitative trends or conclusions
presented in this work.

Two robust features are immediately apparent from Figure~\ref{fig:efree_vs_R0}.
First, the observed innermost circumbinary planets are strongly clustered near the
outer stability boundary. In many systems, $R_0$ lies slightly exterior
to $a_o^{\rm cr}$, indicating that the planets orbit just outside the
region where the empirical criteria of \citet{Georgakarakos2024} predict the
transition from mixed stable--unstable behavior to robust long-term stability.
The exceptions are Kepler-34\,b, Kepler-1647\,b, and BEBOP-3\,b. Both Kepler-1647\,b and BEBOP-3\,b are far outside $a_o^{\rm cr}$. Kepler--34\,b lies marginally interior to the
outer stability boundary and therefore falls within the mixed zone between
$a_i^{\rm cr}$ and $a_o^{\rm cr}$. In this regime, both stable and unstable
orbital configurations may occur, depending on the specific initial conditions
and orbital phases.
Second, the measured $e_{\rm free}$ values are generally small. Most planets
exhibit $e_{\rm free} \lesssim 0.1$, with the median value of
$e_{\rm free}=0.042$, indicating that the present-day circumbinary planet
population is dynamically cold in terms of intrinsic epicyclic motion.

\subsection{Comparison with Single-Star Planetary Systems}
\label{sec:comparison}
\begin{figure}
\centering
\includegraphics[width=0.45\textwidth]{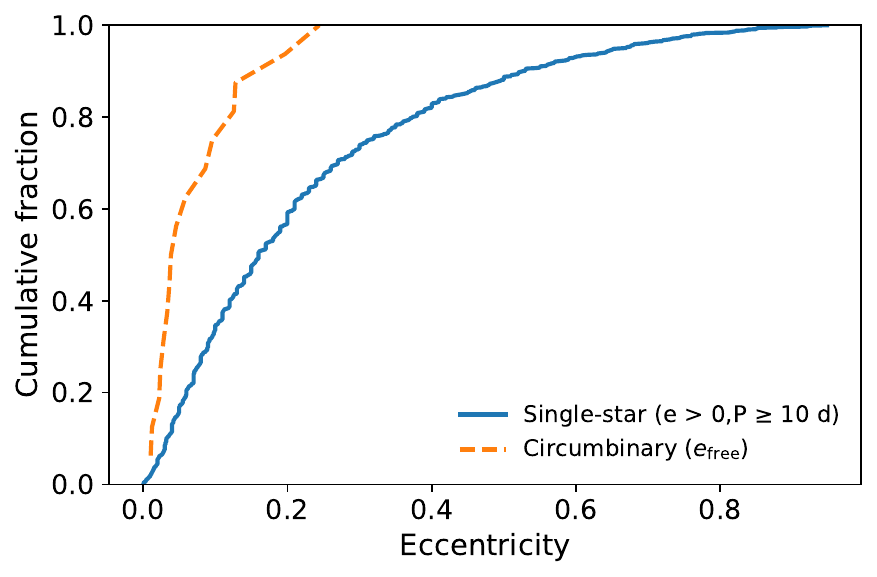}
\caption{
Cumulative distribution functions of free eccentricities $e_{\rm free}$ of circumbinary planets (orange) and osculating Keplerian eccentricities $e_p$ of single-star planets (blue).
}
\label{fig:cdf_comparison}
\end{figure}

To assess whether circumbinary planets constitute a dynamically distinct
population, we compare their free eccentricity distribution with the eccentricity
distribution of exoplanets orbiting single stars.
For single-star systems, forced eccentricity components from the binary perturbation do not exist,
and the osculating Keplerian eccentricity $e_p$ provides a direct measure of intrinsic orbital excitation. 
A comparison between circumbinary $e_{\rm free}$ and single-star $e_p$ is therefore physically meaningful.
The single-star comparison sample is drawn from the NASA Exoplanet Archive\footnote{\url{https://exoplanetarchive.ipac.caltech.edu/}} and
includes all confirmed exoplanets as of 31 December 2025.
To minimize the influence of tidal circularization and poorly constrained
eccentricities, we restrict the sample to planets with orbital periods
$P \geq 10$~days and $e_p > 0$.\footnote{
The single-star planets with $P \geq 10$~days and $e_p$ listed as zero are not included, because most of these do not have good constraints on $e_p$ and are assumed to have $e_p = 0$ in the orbital solutions. They are $< 12\%$ of the sample with $P \geq 10$~days and listed values of $e_p$.}
This yields a total of 1072 single-star planets.
Figure~\ref{fig:cdf_comparison} compares the cumulative distribution function (CDF) of $e_{\rm free}$ of the circumbinary planets with that of $e_p$ of the single-star planets.
Because the degree of tidal circularization depends on orbital period, we also repeated the comparison using a more conservative cutoff of $P \geq 100$~days.
The resulting CDF is not significantly different from that obtained with the $P \geq 10$~days sample, indicating that the comparison is not sensitive to the adopted period cutoff once short-period planets are excluded.

The contrast between the two populations is striking.
The circumbinary CDF rises steeply and
reaches unity at $e_{\rm free} \simeq 0.24$, whereas the single-star CDF
extends to substantially larger eccentricities.
The median $e_p$ of the single-star sample is $0.160$, compared to a
median $e_{\rm free}$ of $0.042$ for the circumbinary planets.
To quantify the statistical significance of this difference in a non-parametric
manner, we perform a two-sample Kolmogorov-Smirnov (K-S) test, which uses
the maximum vertical separation $D$ between the CDF of two samples to measure the probability $p$ that the two samples are drawn from the same parent distribution.
For the circumbinary $e_{\rm free}$ and single-star $e_p$ distributions, $D = 0.461$ and $p = 1.4 \times 10^{-3}$, indicating a highly significant difference between the two populations and strongly disfavouring a common underlying distribution.

Given the relatively small size of the circumbinary planet sample, we further
assess the robustness of this result using bootstrap resampling.
In each bootstrap realization, we randomly resample the single-star eccentricity
distribution with replacement to match the size of the circumbinary sample and
recompute the K-S statistic $D$.
This procedure probes the sensitivity of the inferred distributional difference
to sampling variance in the comparison population.
The resulting bootstrap distribution of $D$ yields a median value of
$D = 0.500$, with a $1\sigma$ confidence interval of $[0.438, 0.625]$.
The consistently large $D$ value across bootstrap realizations confirms
that the observed discrepancy between circumbinary and single-star eccentricity
distributions is robust and not driven by small-number fluctuations.

\section{Stability Filter Hypothesis} \label{sec:hypothesis}

The comparison presented in Section~\ref{sec:results} shows that circumbinary
planets exhibit systematically lower free eccentricities than planets orbiting
single stars and that they preferentially occupy regions close
to their dynamical stability boundary.
Motivated by this result, we investigate whether long-term dynamical stability acts as an
eccentricity-dependent filter on the circumbinary planet population, selectively
removing planets with large intrinsic epicyclic amplitudes.
Specifically, we ask whether the present-day eccentricity distribution of
circumbinary planets could arise naturally from an initial population with the
same eccentricity distribution as planets orbiting single stars, after the
selective removal of dynamically unstable planets.

To test this hypothesis, we perform a Monte Carlo experiment.
In each Monte Carlo realization, we randomly sample the single-star
eccentricity distribution and assign the sampled eccentricities to the observed
circumbinary planets, while keeping all other orbital parameters fixed.
For each planet, we then compare the eccentricity to the corresponding maximum allowed eccentricity
$e_{\max}$ at its orbital location using the inverted inner stability boundary
$a_i^{\rm cr}$ derived from \citet{Georgakarakos2024}.
The empirical stability boundary can be inverted to yield $e_{\rm max}$ because $a_i^{\rm cr}$ depends monotonically on $e_p$ for fixed binary properties.
Eccentricities larger than the corresponding $e_{\max}$ are rejected and redrawn, so that the
simulated sample represents the eccentricity distribution of surviving planets.
This procedure is repeated 500 times, producing an ensemble of
stability-filtered distributions.

Kepler-1647~b, BEBOP-3\,b, and the outer planets in the multi-planet systems Kepler-47 and TOI-1338 are excluded from this analysis, because they are located far from the stability boundary and experience only weak perturbations from the central binaries.
Also, the stability filter is applied directly to the
osculating Keplerian eccentricity $e_p$, which governs orbital stability in the
empirical prescription.
The effect of using $e_p$ instead of $e_{\rm free}$ is small because $e_{\rm forced} \la 0.04$ (with a median of $0.004$) for the observed circumbinary planets (see Table \ref{tab:cbp_dynamics}).
Formulating the stability criteria in terms of free
eccentricity would offer a more physically transparent description based on intrinsic
orbital excitation, but this is beyond the scope of the present paper.

For each Monte Carlo realization, we compare the filtered eccentricity
distribution with the observed circumbinary eccentricity distribution using the
two-sample K-S test, recording the resulting $D$ and
$p$-values.
The filtered simulations yield a median (and $\pm 1\sigma$) $D = 0.455^{+0.091}_{-0.091}$ and a median $p$-value of
$p = 0.211^{+0.268}_{-0.137}$.
In 92.4\% of the realizations, the K-S test returns $p > 0.05$, indicating that
the null hypothesis that the filtered and observed circumbinary eccentricity
distributions are drawn from the same parent distribution cannot be rejected
in the vast majority of cases.
This result suggests that an eccentricity-dependent stability filter is capable
of transforming the single-star eccentricity distribution into one broadly
consistent with the observed circumbinary planet population.

\begin{figure}
\centering
\includegraphics[width=0.45\textwidth]{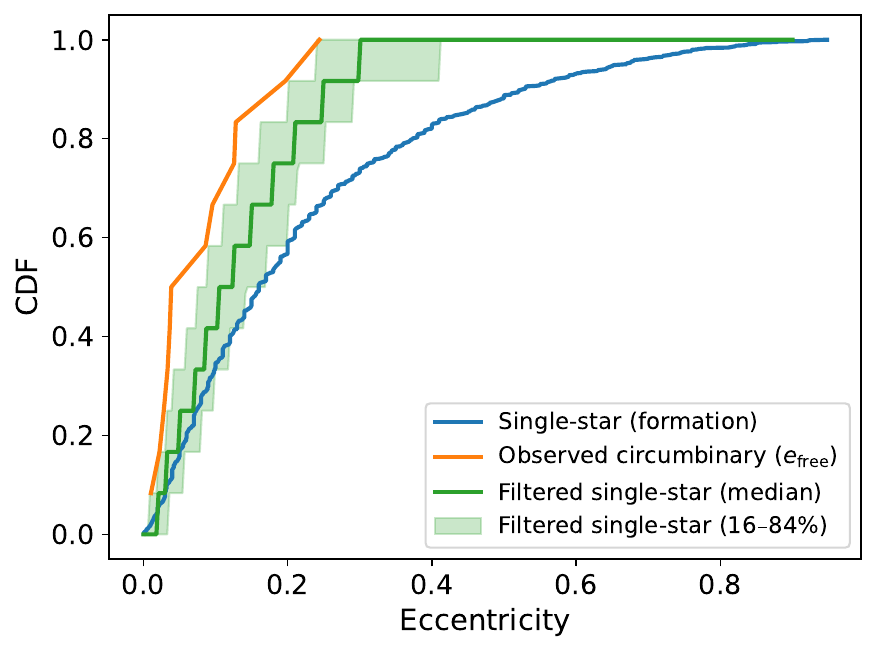}
\caption{
Cumulative distribution functions (CDFs) of planetary eccentricities.
The orange curve shows the observed free eccentricity distribution,
$e_{\rm free}$, of circumbinary planets.
The blue curve corresponds to the osculating Keplerian eccentricity distribution,
$e_p$, of planets orbiting single stars.
The green curve represents the median eccentricity distribution obtained from
the stability-filtered Monte Carlo simulations, while the shaded region indicates
the $\pm1\sigma$ dispersion across 500 realizations.
}
\label{fig:stability_filter_cdf}
\end{figure}

Figure~\ref{fig:stability_filter_cdf} illustrates this result by comparing the
cumulative eccentricity distributions.
The observed circumbinary eccentricity distribution (without Kepler-1647~b, BEBOP-3\,b, and the outer planets of Kepler-47 and TOI-1338) is shown alongside the
single-star distribution and the median stability-filtered distribution, with
the shaded region indicating the $\pm 1\sigma$ scatter among the Monte Carlo
realizations.
The reasonable agreement between the filtered and observed circumbinary distributions supports the hypothesis that the stability filter acts as the primary driver of the low eccentricities observed in circumbinary planets.

\section{Discussion} \label{sec:discussion}

Using the stability boundaries of \cite{Georgakarakos2024} that account for the dependence on planetary eccentricity $e_p$, our analysis of all circumbinary planets with well defined orbital solutions shows that most of the innermost circumbinary planets reside only modestly exterior to the outer critical semimajor axis $a_{o}^{\rm cr}$.
Previous studies have demonstrated that this pile-up near the stability boundary is real and is not due to observational selection effects \citep{Martin2014, Li2016}.

Hydrodynamical simulations have shown that the gravitational torque from a
central binary naturally clears an inner cavity in the circumbinary disk, and
that the cavity edge is in general eccentric and
precesses \citep{Artymowicz1994,Thun2017,Munoz2020}.
The non-axisymmetric, time-dependent gravitational perturbations from the binary and the eccentric disk inhibit the formation of circumbinary planets near their observed locations by planetesimal accretion \citep{Paardekooper2012, Marzari2013, Silbsbee2015}.

Thus most existing models for circumbinary planet formation assume that the planets form at relatively large distances from the central binary, where the gravitational perturbations are weaker and local disk conditions more closely resemble those around single stars, and then migrate inward through disk--planet interactions \citep{Nelson2003, PierensNelson2007, PierensNelson2008, PierensNelson2013, KleyHaghighipour2014, Penzlin2021}.
The migration stops when the planet enters the inner cavity, while the eccentric disk forces the planet into an eccentric orbit.
The final planetary orbit depends on the parameters of the binary and the disk and could be more distant and more eccentric than the observed ones \citep{PierensNelson2013}.
\citet{Penzlin2021} have performed hydrodynamical simulations of ten circumbinary systems and found that for six systems with moderate binary eccentricities ($0.1 \la e_{AB} \la 0.21$), the final planetary orbits can match the observed ones in both position and eccentricity, if the disk viscosity is low and the planet opens a partial gap in the disk and forces the disk to become circularized.

Our finding that the eccentricity distribution of the innermost circumbinary planets is consistent with that of single-star planets filtered by dynamical stability means that the low eccentricities of the innermost circumbinary planets are not necessarily the outcome of disk-planet interactions alone.
The highly eccentric orbits of many exoplanets around single stars are acquired through post-disk dynamical processes such as planet-planet scattering \citep[e.g.,][]{Chatterjee2008, JuricTremaine2008}.
The combination of disk-induced migration and eccentricity damping/excitation and post-disk dynamical processes could have resulted in a much wider underlying distribution of free eccentricities for the circumbinary planets, but the planets with eccentricities above the stability limit are not long-term stable and are subsequently removed by dynamical instability.

An implication of the stability-filter hypothesis is that circumbinary
planets crossing the stability boundary are not merely removed from the
observable circumbinary population, but are redistributed into a small number of dynamical
outcomes. For a  binary configuration with $M_B/(M_A + M_B) = 0.1$ and $a_{AB} = 1$\,au, \citet{Sutherland2016}
showed that $\sim 80\%$ of unstable circumbinary planets are ejected
from the system, most of the remaining unstable planets collide with one of the stellar
components, and only $\sim 0.16\%$ are captured into bound circumstellar orbits.
\citet{Smullen2016} reached a similar conclusion from $N$-body simulations of planet-planet scattering in circumbinary multi-planet systems.

The most common outcome, planetary ejection, connects circumbinary
instability to the population of free-floating planets.
Microlensing
surveys have provided evidence for a substantial population of free-floating planets \citep{Mroz2020, Koshimoto2023, Sumi2023}.
Dynamical interactions
in binary-star systems have long been recognized as an efficient channel for
ejecting planets into interstellar space \citep{Nelson2003}.
In the stability-filter Monte Carlo experiment in Section \ref{sec:hypothesis}, an average of $3.5$ planets are rejected for $11$ surviving circumbinary planets. If we assume that $\sim 80\%$ of these are ejected \citep{Sutherland2016}, then $0.25$ free-floating planet is formed per surviving planet. But this is likely an underestimate because it does not account for the complete planet formation and ejection history. \citet{Coleman2024} has found from numerical simulations of planet formation around binary stars that each binary could eject $2$--$7$ planets.
Measurements of the velocity dispersion and mass function
of free-floating planets may provide constraints on the contribution of circumbinary
instability, as opposed to ejection from planet-planet scattering around single stars \citep{Coleman2024, Zhai2025}.

The less common channel of collision or tidal engulfment by one of the stars may produce stellar
chemical anomalies in binary systems whose components were initially chemically
homogeneous, although such signatures are expected to be difficult to detect for close binaries \citep{Desidera2004,Sutherland2016}.
Planet-star mergers may also produce optical or x-ray transients \citep{Metzger2012}.
For both signatures, it is unclear how one could distinguish the engulfment of circumbinary and circumstellar planets.

Even more rarely,
unstable circumbinary planets may be captured onto circumstellar orbits. Such
scattering-induced capture can produce circumstellar planets on orbits that are difficult to
explain through in-situ formation \citep{Gong2018}. The recently reported retrograde,
nearly coplanar circumstellar planet in the $\nu$~Octantis binary system provides a possible
example of this pathway, in which perturbations associated with the secondary's
evolution to a white dwarf may have enabled the conversion of an originally circumbinary
planet into a bound circumstellar survivor \citep{Cheng2025}.

\section{Conclusions} 
\label{sec:conclusions}

In this work, we have investigated the dynamical state of the
observed circumbinary planet population using free eccentricity $e_{\rm free}$, which isolates the epicyclic motion from binary-driven forced oscillations.
We found that the free eccentricities are systematically low, with most planets exhibiting $e_{\rm free} \lesssim 0.1$ and the median value of $e_{\rm free} = 0.042$.
A direct statistical comparison further reveals that the free-eccentricity
distribution of circumbinary planets differs from the eccentricity distribution
of single-star planets at high significance.
At the same time, we found that the majority of the innermost circumbinary planets are strongly clustered near the outer stability boundary $a_{o}^{\rm cr}$ that accounts for the dependence on planetary eccentricity.
The coexistence of near-critical orbital locations and low free eccentricities
suggests that long-term dynamical stability plays a central role in sculpting
the observed circumbinary planet population.

Motivated by these findings, we have tested an eccentricity-dependent
stability filter hypothesis, in which circumbinary planets with intrinsic eccentricities above the stability limit are removed.
Monte Carlo experiment demonstrated that applying such a stability filter
to an eccentricity distribution similar to that of single-star planets naturally reproduces the
observed circumbinary eccentricity distribution.
An important implication of this picture is that dynamical instability of circumbinary planets redistributes
them into distinct dynamical outcomes.
Unstable planets are expected to be predominantly ejected as free floating planets, with smaller
fractions undergoing planet-star collisions and, more rarely, capture into circumstellar orbits.

Any discrepancy between the eccentricity distribution of observed circumbinary planets and that of single-star planets filtered by dynamical stability could provide important clues to additional effects from migration and eccentricity evolution in circumbinary disks and post-disk dynamical processes.
There is a hint in Figure \ref{fig:stability_filter_cdf} that the stability-filtered eccentricity distribution of single-star planets extends to eccentricities higher than the eccentricity distribution of the observed circumbinary planets, but this is not statistically significant at the present time due to the relatively small size of the circumbinary planet sample.
Future surveys such as \textit{PLATO} \citep{Rauer2014}, \textit{Earth 2.0} \citep{Ge2022}, and next-generation radial-velocity programs will expand the samples of circumbinary planets and free-floating planets and will therefore provide critical tests of whether dynamical stability is the dominant agent shaping the architecture of circumbinary planetary systems.

\begin{acknowledgments}
We thank Shangfei Liu for informative discussions. This work was supported by a postgraduate studentship at the University of Hong Kong (Q.J.) and Hong Kong RGC grant 17309323 (Q.J.\ and M.H.L.).
\end{acknowledgments}

\appendix
\section{Initial Conditions for Numerical Integrations}

\begin{deluxetable*}{l l r r r r r r r}
\tablecaption{
Initial Conditions of Numerical Integrations
}
\label{tab:initial_conditions}

\tabletypesize{\scriptsize}
\tablewidth{0pt}

\tablehead{
\colhead{System} & \colhead{Body} & \colhead{$m$ ($M_\sun$)}
& \colhead{$x$ (au)} & \colhead{$y$ (au)} & \colhead{$z$ (au)}
& \colhead{$v_x$ (au\,yr$^{-1}$)} & \colhead{$v_y$ (au\,yr$^{-1}$)} & \colhead{$v_z$ (au\,yr$^{-1}$)}
}

\startdata
Kepler-16 & A & 0.68970000 & \nodata & \nodata & \nodata & \nodata & \nodata & \nodata \\
         & B & 0.20255000 & $1.63047\times10^{-5}$ & 0.259754104 & $3.92302\times10^{-6}$ & -10.4302223 & -0.22957758 & $-5.03929\times10^{-6}$ \\
         & b & $3.17878\times10^{-4}$ & -0.206296695 & 0.678267631 & -0.003623941 & -6.73232485 & -2.02126399 & 0.011183097 \\
Kepler-34 & A & 1.04790000 & \nodata & \nodata & \nodata & \nodata & \nodata & \nodata \\
         & B & 1.02080000 & $6.37775\times10^{-4}$ & -0.329163883 & $1.46435\times10^{-6}$ & 11.20359473 & 3.71291147 & $-1.92466\times10^{-4}$ \\
         & b & $2.10009\times10^{-4}$ & -0.678197187 & 0.931749919 & -0.012518131 & -7.33442521 & -3.59440967 & -0.25384261 \\
Kepler-35 & A & 0.88770000 & \nodata & \nodata & \nodata & \nodata & \nodata & \nodata \\
         & B & 0.80940000 & $-4.70480\times10^{-4}$ & 0.151179122 & $-2.45375\times10^{-7}$ & -22.49496819 & 0.12052491 & $1.35969\times10^{-4}$ \\
         & b & $1.21233\times10^{-4}$ & -0.467522330 & 0.376126836 & -0.007908644 & -6.97692366 & -7.97269016 & -0.19775933 \\
Kepler-38 & A & 0.95000000 & \nodata & \nodata & \nodata & \nodata & \nodata & \nodata \\
         & B & 0.24900000 & $3.43187\times10^{-4}$ & 0.162055636 & $-7.66322\times10^{-7}$ & -16.17820109 & -0.00468437 & $5.09324\times10^{-6}$ \\
         & b & $2.08780\times10^{-4}$ & -0.147159902 & -0.442536683 & -0.001426680 & 9.54725859 & -3.13852820 & -0.007903441 \\
Kepler-47 & A & 0.95739126 & \nodata & \nodata & \nodata & \nodata & \nodata & \nodata \\
         & B & 0.34166266 & -0.079584728 & 0.007638246 & $7.04468\times10^{-7}$ & -1.87656925 & -25.48842698 & $2.15022\times10^{-4}$ \\
         & b & $6.20816\times10^{-6}$ & 0.130220991 & 0.249999716 & 0.000803163 & -12.05258556 & 6.35376282 & -0.002940257 \\
         & d & $5.71170\times10^{-5}$ & 0.239830426 & -0.647832580 & -0.005209959 & 8.06267311 & 3.17732854 & 0.165119616 \\
         & c & $9.53060\times10^{-6}$ & -0.387202763 & 0.927124205 & 0.000715135 & -6.47720785 & -2.62561800 & -0.17126545 \\
PH1 & A & 1.38400000 & \nodata & \nodata & \nodata & \nodata & \nodata & \nodata \\
    & B & 0.38600000 & 0.063687224 & -0.145159441 & $1.92709\times10^{-6}$ & 21.40070669 & 4.79344822 & $2.73767\times10^{-5}$ \\
    & b & $4.94088\times10^{-5}$ & -0.667292745 & 0.002971402 & 0.010513019 & 0.063365305 & -9.94856154 & -0.46341928 \\
Kepler-413 & A & 0.82000000 & \nodata & \nodata & \nodata & \nodata & \nodata & \nodata \\
          & B & 0.54230000 & 0.062236347 & -0.075994129 & $4.71254\times10^{-6}$ & 18.65111019 & 14.73816194 & $2.44094\times10^{-4}$ \\
          & b & $2.00900\times10^{-4}$ & 0.355301643 & -0.057426296 & -0.022094830 & 0.54622055 & 12.09885699 & 0.51837981 \\
Kepler-453 & A & 0.94360563 & \nodata & \nodata & \nodata & \nodata & \nodata & \nodata \\
          & B & 0.19505991 & 0.056828079 & 0.186464629 & $2.19911\times10^{-8}$ & -14.10489632 & 4.44693435 & $-2.09496\times10^{-6}$ \\
          & b & $4.35879\times10^{-7}$ & 0.408794099 & -0.49643253 & -0.005101874 & 6.51019264 & 3.57696189 & -0.29048079 \\
Kepler-1647 & A & 1.22067659 & \nodata & \nodata & \nodata & \nodata & \nodata & \nodata \\
           & B & 0.96776600 & 0.085701393 & 0.099170716 & $-4.74580\times10^{-5}$ & -16.30486753 & 19.37905164 & -0.001088677 \\
           & b & 0.00145160 & -0.023290258 & 2.643379428 & 0.099118711 & -5.78116051 & -0.33907424 & -0.21744078 \\
Kepler-1661 & A & 0.84085345 & \nodata & \nodata & \nodata & \nodata & \nodata & \nodata \\
           & B & 0.26234728 & -0.148504283 & -0.145658627 & $7.31641\times10^{-8}$ & 9.72272023 & -9.56736106 & $7.92571\times10^{-5}$ \\
           & b & $5.11074\times10^{-5}$ & -0.077365732 & 0.596308874 & 0.008111823 & -8.67366669 & -0.88653178 & 0.081293494 \\
TOI-1338~b & A & 1.03784971 & \nodata & \nodata & \nodata & \nodata & \nodata & \nodata \\
         & B & 0.29738877 & -0.087752293 & -0.100165333 & $-1.20759\times10^{-6}$ & 12.57361820 & -14.97561340 & $4.42121\times10^{-5}$ \\
         & b & $9.06017\times10^{-5}$ & 0.368732116 & 0.302722444 & -0.007943587 & -5.90058337 & 8.29308224 & 0.026489688 \\
TOI-1338~c & A & 1.03800000 & \nodata & \nodata & \nodata & \nodata & \nodata & \nodata \\
         & B & 0.31300000 & -0.088535353 & -0.104350637 & $-1.15105\times10^{-6}$ & 12.71146549 & -14.63379379 & $4.35871\times10^{-5}$ \\
         & b & $9.06906\times10^{-5}$ & -0.403870583 & -0.141070764 & 0.007207381 & 4.61839544 & -10.45134397 & 0.009781672 \\
         & c & $1.95799\times10^{-4}$ & 0.576644087 & -0.545818282 & $2.46221\times10^{-6}$ & 5.63470145 & 5.95292862 & $7.04292\times10^{-5}$ \\
TIC 172900988 & A & 1.23855333 & \nodata & \nodata & \nodata & \nodata & \nodata & \nodata \\
             & B & 1.20216020 & 0.060271941 & -0.235071964 & $-2.67610\times10^{-5}$ & 13.75734526 & 10.13794725 & $4.65135\times10^{-5}$ \\
             & b & 0.00247249 & 0.902971587 & -0.215232495 & 0.016801527 & 2.66224554 & 9.45896586 & -0.15021293 \\
BEBOP-3 & A & 1.08300000 & \nodata & \nodata & \nodata & \nodata & \nodata & \nodata \\
        & B & 0.26150000 & 0.101959374 & 0.059061919 & 0.000000000 & -11.83445084 & 17.92651084 & 0.000000000 \\
        & b & $5.32660\times10^{-4}$ & 1.443824648 & -0.433360921 & 0.000000000 & 2.97042923 & 4.98530274 & 0.000000000 \\
\enddata
\tablecomments{State vectors are given in Jacobi coordinates.}
\end{deluxetable*}

\bibliography{bibliography}{}
\bibliographystyle{aasjournalv7}

\end{document}